\documentclass[11pt,letterpaper,onecolumn]{article}
\usepackage[letterpaper,margin=1.04in,includefoot,footskip=24pt]{geometry}
\usepackage[T1]{fontenc}
\usepackage{lmodern}
\usepackage{amsmath,amssymb,amsthm}
\usepackage{microtype,enumitem,needspace}
\usepackage{tikz}
\definecolor{blueink}{HTML}{00008C}
\definecolor{teal}{HTML}{006C66}
\usepackage[
  unicode=true,bookmarksnumbered=true,bookmarksopen=true,bookmarksopenlevel=1,bookmarksdepth=2,
  colorlinks=true,linkcolor=blueink,citecolor=blueink,urlcolor=blueink,
  pdftitle={A Deterministic (2+epsilon)-Approximation for Steiner Tree under Terminal Updates},
  pdfauthor={Jeff Giliberti, MohammadTaghi Hajiaghayi, Mohammad Mahdavi, Xinchen Yang},
  pdfdisplaydoctitle=true
]{hyperref}

\makeatletter
\g@addto@macro\normalsize{\@setfontsize\normalsize{11.1pt}{13.8pt}}
\makeatother
\newtheorem{theorem}{Theorem}[section]
\newtheorem{lemma}[theorem]{Lemma}
\newtheorem{proposition}[theorem]{Proposition}
\newcommand{\OPT}{\operatorname{OPT}}
\newcommand{\Ot}{\widetilde O}
\newcommand{\eps}{\varepsilon}
\newcommand{\pos}[1]{\left(#1\right)_{+}}
\newcommand{\KK}{\mathcal K}
\newcommand{\HC}{\mathcal H}
\newcommand{\rt}{r_\star}
\newcommand{\dd}{\widehat d}
\newcommand{\lacki}{\L{}\k{a}cki}
\newcommand{\blockstart}{\textsc{StartBlock}}
\newcommand{\toggle}{\textsc{Toggle}}

\newcounter{algorithm}
\newenvironment{algobox}[3]{%
  \par\addvspace{1.05\baselineskip}\noindent\begin{minipage}{\linewidth}%
  \refstepcounter{algorithm}\hrule height .7pt\vspace{5pt}%
  \textbf{Algorithm \thealgorithm.}\enspace #1\par\vspace{4pt}\hrule height .4pt\vspace{2pt}%
  \textbf{Input.} #2\par
  \textbf{Output.} #3\par
  \begin{enumerate}[label=\arabic*.,leftmargin=2em,itemsep=2.5pt,topsep=4pt,parsep=0pt]%
}{%
  \end{enumerate}\vspace{2pt}\hrule height .7pt\end{minipage}\par\addvspace{1.05\baselineskip}%
}

\begin{document}
\pdfbookmark[1]{Title and abstract}{title}
\vspace*{0.7em}
\begingroup
\hypersetup{linkcolor=black}
\renewcommand{\thefootnote}{\fnsymbol{footnote}}
\begin{center}
  {\LARGE A Deterministic $(2+\eps)$-Approximation\\
  for Steiner Tree under Terminal Updates\par}
  \vspace{1.1em}
  {\large
    Jeff Giliberti\footnote{University of Maryland, College Park. Emails:
      \texttt{jeffgili, hajiagha, mahdavi, xcyang@umd.edu}.}\qquad
    MohammadTaghi Hajiaghayi\footnotemark[1]\\[4pt]
    Mohammad Mahdavi\footnotemark[1]\qquad
    Xinchen Yang\footnotemark[1]\par}
\end{center}
\endgroup
\setcounter{footnote}{0}

\begingroup
\let\small\normalsize
\begin{abstract}
We study Steiner tree under terminal insertions and deletions in a fixed undirected
graph with $n$ vertices, $m$ edges, and positive edge weights. For every
$0<\eps\le 1$, we give a deterministic $(2+\eps)$-approximation with
$\Ot(\sqrt n/\eps)$ amortized update time and constant-time cost queries.
Reporting a Steiner tree takes time linear in its size. We use
$\Ot(n(m+n))$ preprocessing time and $O_\eps(n^2)$ space.

For general graphs, \lacki, O\'cwieja, Pilipczuk, Sankowski, and Zych [STOC~'15]
gave a $(6+\eps)$-approximation in $\Ot_\eps(\sqrt n\log D)$ expected amortized
update time, where $D$ is the spread of the graph metric. We extend their planar
$(2+\eps)$ guarantee to general graphs and remove the dependence on $D$. Our algorithm
maintains a minimum spanning tree of a sparse graph on the terminals. For graphs with $\Ot(n)$ edges, we give a second deterministic $(2+\eps)$-approximation in
$\Ot_\eps(n^{1/2+\sigma})$ amortized update time with strongly subquadratic
preprocessing time and space for any fixed $0<\sigma\le 1/4$.
\end{abstract}
\endgroup

\section{Introduction}

The Steiner tree problem asks for a minimum-weight tree connecting a specified
set of vertices, called terminals. In a network, the terminals are the vertices
that require service, while any vertex can serve as an intermediate node. We
consider a fixed network in which terminals can be inserted and deleted. A
vertex that ceases to be a terminal can still connect other terminals.

A classical $2$-approximation computes a minimum spanning tree (MST) on the
terminals, with edge weights given by shortest-path distances~\cite{kmb,mehlhorn}.
Since the network stays fixed, we can compute these distances once. However,
a single terminal insertion or deletion can change $\Theta(n)$ edges of the
complete graph on the terminals. Listing these changes alone takes linear time.

\lacki, O\'cwieja, Pilipczuk, Sankowski, and Zych~\cite[Theorems~6.15 and~6.17]{lacki}
gave a $(6+\eps)$-approximation for general graphs in
$\Ot_\eps(\sqrt n\log D)$ expected amortized time per update. Here $D$ is the ratio
of the largest to the smallest nonzero distance. For planar graphs they achieved
a $(2+\eps)$-approximation in $\Ot_\eps(\sqrt n\log D)$ amortized update time.
This raises the following question.
\begin{center}
\itshape
Can we maintain a $(2+\eps)$-approximate Steiner tree in general graphs\\
in $\Ot_\eps(\sqrt n)$ amortized time per terminal insertion or deletion?
\end{center}
\vspace{0.3em}

\subsection{Our results}

We give a deterministic algorithm achieving this bound. On sparse graphs,
we can also avoid the all-pairs distance table with a small increase in the
update time.

Let $G=(V,E,w)$ be a fixed connected undirected simple graph with $n\ge 2$ vertices,
$m$ edges, and positive edge weights. For a terminal set $R\subseteq V$, let
$\OPT(R)$ be the minimum weight of a Steiner tree spanning $R$. We write $d$ for
shortest-path distance in $G$, $M(R)$ for the weight of a terminal-metric MST,
and $d(F)=\sum_{uv\in F}d(u,v)$ for the weight of a tree $F$ on $R$.

Both algorithms are online. They maintain $F$ explicitly and report a tree in $G$ on request.
They allow an arbitrary initial terminal set and adaptive sequences of
terminal insertions and deletions. For at most one terminal we use the trivial tree
of weight zero. We assume unit-time arithmetic and comparisons on real weights.
The notation $\Ot$ suppresses polylogarithmic factors in $n$, and subscripts
indicate dependence on parameters.

Our first algorithm obtains the planar approximation ratio on general graphs and
removes the dependence on $D$ from the update time.

\begin{theorem}[General graphs]\label{thm:main}
For every $0<\eps\le 1$, a deterministic fully dynamic algorithm maintains a tree
$F$ on the current terminals with
\[
             \OPT(R)\le M(R)\le d(F)\le(2+\eps)\OPT(R).
\]
Each update takes $\Ot(\sqrt n/\eps)$ amortized time. The algorithm returns
$d(F)$ in $O(1)$ time and reports a tree $T$ in $G$ spanning $R$ with
$w(T)\le d(F)$ in $O(1+|E(T)|)$ time. It takes $\Ot(n(m+n))$ preprocessing time
and $O_\eps(n^2)$ space.
\end{theorem}

In particular, choosing $\eps=1/\log(2n)$ gives a $(2+o(1))$-approximation in
$\Ot(\sqrt n)$ amortized update time. The amortized number of changes to $F$
is also $\Ot(\sqrt n/\eps)$.

Consider a path with just its two endpoints as terminals. If we repeatedly
delete and reinsert one endpoint, only one edge of $F$ changes. In $G$, every
feasible solution when both endpoints are terminals contains all $n-1$ edges.
When only one terminal remains, any finite-factor approximation has weight zero.
This is why we distinguish maintaining $F$ from reporting $T$.

Theorem~\ref{thm:main} uses an all-pairs distance table.
The general-graph algorithm of~\cite[Theorem~6.15]{lacki} starts with no terminals
and takes
$\Ot_\eps(\sqrt n(m+n\log D))$ expected preprocessing time and
$\Ot_\eps(n^{3/2}\log D)$ expected space. We use $\log x=\max\{1,\log_2 x\}$.
Our second algorithm achieves strongly subquadratic preprocessing time and
space on sparse graphs while preserving the approximation ratio.

\begin{theorem}[Sparse graphs]\label{thm:sparse}
For $m=\Ot(n)$, $0<\eps\le 1$, and $0<\sigma\le 1/4$, a deterministic
fully dynamic algorithm maintains a tree $F$ on $R$ and a value $C$ with
\[
                  M(R)\le d(F)\le C\le(2+\eps)\OPT(R).
\]
Each update takes $\Ot_\eps(n^{1/2+\sigma})$ amortized time. The algorithm returns
$C$ in $O(1)$ time and reports a tree in $G$ spanning $R$ of weight at most $C$
in $O(m+n\log n)$ time. Preprocessing time and space are
$\Ot_\eps(n^{2-\sigma/j})$, where $j=\lceil 8/\eps\rceil$.
\end{theorem}

Here $C$ is the sum of the estimated lengths of the edges of $F$. For example,
$\sigma=1/8$ gives $\Ot_\eps(n^{5/8})$ amortized update time and
$\Ot_\eps(n^{2-1/(8j)})$ space.

\subsection{Related work}

\paragraph{Distance oracles and terminal updates.}
One approach in~\cite{lacki} uses a dynamic vertex-color distance oracle to find
replacement edges. Such an oracle supports recoloring a vertex and asking for
the distance from a vertex to the nearest vertex of a specified color.
On dense graphs, the online matrix-vector multiplication (OMv) conjecture
rules out a fully dynamic oracle distinguishing distance one from distance
at least three with
polynomial preprocessing and both amortized update time and query time
$O(n^{1-\eta})$ for any constant $\eta>0$~\cite[Corollary~3.8]{omv}.
This bound concerns queries to a color class. Our queries specify both
endpoints in $G$.

A second approach in~\cite[Section~7]{lacki} uses a bipartite graph in which
terminals connect through common neighbors. It maintains a minimum spanning
forest and prunes auxiliary leaves. We also use common neighbors to identify
pairs of terminals. In our algorithm only the terminals participate in the MST,
and the order of the terminals at each common neighbor determines which pairs
we maintain.

\paragraph{Other models.}
Imase and Waxman~\cite{iw} studied the number of changes to a tree as terminals
arrive and depart. Gupta and Kumar~\cite{gk} obtained a constant-competitive
algorithm making a constant number of edge changes per request on average.
A bound on the number of changes leaves open how quickly the algorithm can
find them.

For points on a fixed-dimensional Euclidean grid $[\Delta]^k$, Chan, Goranci,
Jiang, Wang, and Xue~\cite[Theorem~4]{chan} maintain an implicit
$(1+\eps)$-approximate tree. For fixed dimension and accuracy, the $i$th
operation takes $\log(i/\eta)\cdot\mathrm{polylog}(\Delta)$ amortized time,
and membership and neighbor queries take $\mathrm{polylog}(\Delta)$ time.
For any fixed sequence the approximation holds at all times with probability
at least $1-\eta$, for any $0<\eta<1$.

When the graph itself changes, even the distances between terminals that remain in
the set may change. Bergamaschi, Henzinger, Probst Gutenberg, Vassilevska Williams,
and Wein~\cite[Theorem~7.3]{berg} handle both edge and terminal updates in unweighted
graphs. They maintain an explicit $(2+\eps)$-approximate tree with high probability
against an oblivious adversary in $|R|n^{1+o(1)}$ worst-case time per terminal
update. For fixed terminals and polynomially bounded edge weights, our earlier
algorithm~\cite[Theorem~1.1]{edge} achieves an $O_\zeta(1)$-approximation in
$\Ot(n^{1/2+\zeta})$ amortized update time for every fixed $0<\zeta<1/2$.
In the present problem, distances stay fixed but the deletion of a terminal
can remove a vertex of arbitrarily large degree from the terminal tree.
Section~\ref{sec:overview} explains how we handle such deletions.

\subsection{Technical overview}\label{sec:overview}

Our algorithm has two ingredients. We maintain a graph on the terminals in
which a single update changes few edges. We then show how to augment this
graph so that its MST has weight at most $2+\eps$ times the Steiner optimum.
The main difficulty is to maintain this guarantee when a terminal deletion
causes a large decrease in the optimum.

\paragraph{Which pairs should we maintain?}
Suppose a vertex $x$ is close to many terminals. We sort these terminals by
distance from $x$ and connect consecutive pairs. For every radius $h$, the
terminals within distance $h$ form a prefix of the list. They are therefore
connected by edges of length at most $2h$. Inserting a terminal anywhere in
the list changes at most three edges.

How do we keep a terminal from appearing on too many lists? For fixed $\eps$,
we choose $\Ot(\sqrt n)$ landmarks so that every vertex has a landmark among
its $\Theta_\eps(\sqrt n)$ closest vertices. A terminal appears on the list
of every landmark and of every vertex strictly closer than the nearest landmark.
Thus each terminal belongs to $\Ot_\eps(\sqrt n)$ lists. For a pair of terminals
at distance $y$, either one appears on the other's list or some landmark lies
within distance $2y$ of both. The lists therefore connect the pair by edges
of length at most $4y$. Applying this bound to each edge of a terminal-metric
MST would lose a factor of four.

\paragraph{Short and long connections.}
Consider Kruskal's algorithm just after it has processed the edges of length
at most $z$. The number of components minus one is the number of MST edges
still to be added. Integrating this count over all $z$ gives the MST weight.
We choose a cutoff $t$. Below $t$ we bound the count using the lists, and
above $t$ we first consider the complete terminal metric.

Why should these two contributions together be close to twice the optimum?
Comparing each separately with an optimal tree could count the same tree twice.
We instead fix one optimal Steiner tree and associate components with its edges.
For each edge, the radii $z/2$ at which we can count a component against it
lie in an interval of the edge's length. A terminal may be close to a vertex
but absent from its list. Restricting the count to terminals on the list
can therefore shift the interval to the right. Since we use the lists only
below the cutoff, such a shift can only shorten the portion we count there.
Above the cutoff we use the original interval. Together the two portions have
length at most the edge's length.

This argument leaves out components containing a terminal within distance
$z/2$ of a landmark. At any given threshold all terminals this close to the
same landmark are already connected. Hence the extra area below $t$ is at
most the number of landmarks times $t$.

\paragraph{How many long connections do we need?}
We choose a set of representative terminals and add a clique on them. If every
terminal is within distance $t/4$ of its representative, the lists already
connect them at threshold $t$. Above $t$ the number of components is therefore
at most the number in the clique. Moving both endpoints of a metric edge to
their representatives increases its length by at most the sum of the two
distances moved. We show that when these distances are small compared with $t$,
the total increase above the cutoff is small compared with the optimum. This
also accounts for edges that cross the cutoff when their endpoints move.

\paragraph{Choosing the cutoff under deletions.}
A small cutoff limits the contribution of the landmarks but may require many
representatives. If we choose the cutoff in proportion to the current tree
weight, deleting one distant terminal can immediately make the cutoff too large.

We divide the updates into blocks of $B$ updates. At the start of a block we
remove the $B$ heaviest edges from a copy of the maintained tree. To see why,
consider the initial terminals that have survived so far. At any threshold,
adding back the at most $B$ missing terminals increases the component count
of their metric graph by at most $B$. Removing the $B$ heaviest edges
subtracts precisely this allowance from the number of tree edges above every
threshold, down to zero. We use this fact to bound the remaining weight by
a constant times the current optimum.

We choose the cutoff in proportion to this remaining weight divided by the
number of landmarks. Traversing the remaining forest twice along each edge
lets us partition its vertices into groups of small diameter. The smaller the
remaining weight, the shorter the walks we must partition. This keeps the
number of groups small even for a small cutoff.

Each group with a surviving member keeps one representative. Newly inserted
terminals represent themselves, including those deleted and reinserted in the
same block. For fixed $\eps$, we take $B=\Theta_\eps(\sqrt n)$ and obtain
$\Ot_\eps(\sqrt n)$ representatives. Between rebuilds, a terminal update
affects at most one group and changes only $\Ot_\eps(\sqrt n)$ clique edges.
The entire clique takes $\Ot_\eps(n)$ time to rebuild once per block.

\paragraph{Organization.}
Section~\ref{sec:witness} gives the construction of the lists.
Section~\ref{sec:cutoff} proves the joint bound on the two distance ranges,
and Section~\ref{sec:reps} shows how to use representatives.
Sections~\ref{sec:blocks} and~\ref{sec:implementation} give the fully dynamic
algorithm and prove Theorem~\ref{thm:main}. Section~\ref{sec:sparse} proves
Theorem~\ref{thm:sparse}. Section~\ref{sec:scope} discusses the factor two
and the tradeoff between update time and space.

\section{Preliminaries and the graph of consecutive pairs}\label{sec:witness}

The algorithm maintains an MST of a graph $\HC$ on $R$. Its edges come from two
sources. At each vertex of $G$, we maintain an ordered list of terminals
and connect consecutive pairs. We also maintain a clique on a set $S\subseteq R$
of representatives. Between rebuilds, an update changes at most three pairs per
affected list and replaces at most one representative. We construct the lists in
this section and choose $S$ in Section~\ref{sec:blocks}.

\subsection{Terminal distances and dynamic minimum spanning forests}

For $X\subseteq V$, let $\KK_X$ be the complete graph on $X$ with edge lengths $d$.
Its MST has weight $M(X)$. When $X=R$ we call it the terminal metric.
The classical bound
of Kou, Markowsky, and Berman~\cite{kmb} gives
\begin{equation}\label{eq:metric}
   \OPT(X)\le M(X)\le 2\OPT(X).
\end{equation}
Indeed, expanding the edges of a metric MST into shortest paths gives a connected
subgraph spanning $X$. Conversely, doubling the edges of an optimal Steiner tree,
taking an Euler tour, and shortcutting to $X$ gives a tour of length at most
$2\OPT(X)$. Deleting one edge gives a spanning path. In particular, whenever
$X\subseteq R$, we have $M(X)\le 2\OPT(R)$, since $\OPT(X)\le\OPT(R)$.

We fix an order on vertices and edges to break ties. The following result
allows us to analyze updates by counting changes to the edges of $\HC$.

\begin{lemma}[Holm, de Lichtenberg, and Thorup~{\cite[Theorem~8 and Section~5]{hdt}}]
\label{lem:msf}
Starting with an edgeless graph on $n$ vertices, one can deterministically
maintain a minimum spanning forest in $O(\log^4 n)$ amortized time per edge
insertion or deletion. If there are at most $m'$ edges at any time, the
structure uses $O((n+m')\log n)$ space.
\end{lemma}

The structure identifies the edges entering and leaving the forest.
With a fixed order refining the edge weights, an insertion or deletion
causes at most one exchange by the cycle and cut properties. We record
these changes in adjacency lists and update the total weight. Vertices
outside $R$ are isolated and omitted from component counts on $R$.

\subsection{Two parts of the MST weight}

Let $X$ be a nonempty connected graph with nonnegative edge lengths $\ell$. We write
$\kappa_X(z)$ for the number of components of the graph on the same vertices
with just the edges of length at most $z$. In particular, isolated vertices count
as components. For a vertex set $R$ we write $c_R(z)=\kappa_{\KK_R}(z)$ and use the same
notation for other subsets of $V$.

For any MST $T_X$, the edges of $T_X$ of length at most $z$ induce exactly the
same components. Otherwise, an edge of length at most $z$ joining two different
tree components could replace a heavier edge on the tree path between its
endpoints. Thus exactly $\kappa_X(z)-1$ tree edges have length greater than $z$.
Integrating this count on either side of a cutoff $t\ge 0$ gives
\begin{align}
 \mathcal L_t(X)&=\sum_{e\in T_X}\min\{\ell(e),t\}
     =\int_0^t(\kappa_X(z)-1)\,dz, \label{eq:low}\\
 \mathcal U_t(X)&=\sum_{e\in T_X}\pos{\ell(e)-t}
     =\int_t^\infty(\kappa_X(z)-1)\,dz, \label{eq:tail}
\end{align}
where $y_+=\max\{0,y\}$. Their sum is the MST weight. Kruskal's algorithm
can use the same edge order for both transformed lengths, so $T_X$ minimizes
each sum separately. We define both sums to be zero on the empty graph.

The quantity $H_t(R)=\mathcal U_t(\KK_R)$ measures the contribution of the
terminal metric above the cutoff. We now construct a graph that will be used to
bound the contribution below the cutoff.

\subsection{Maintaining consecutive pairs}

A terminal should belong to few lists, but nearby terminals should occur together
on some list. We use the two-level construction of Thorup and Zwick~\cite{tz}.
For an integer $1\le K\le n$, let $N_K(v)$ consist of the first $K$ vertices
in increasing order of $(d(v,x),x)$, including $v$. We choose a set $P$ of
landmarks meeting every $N_K(v)$. Let $p=|P|$. The lists containing $v$ when
it is a terminal are indexed by
\begin{equation}\label{eq:bunch}
   A(v)=P\cup D(v),\qquad
   D(v)=\{x\in V:d(v,x)<r(v)\},\qquad r(v)=d(v,P).
\end{equation}
In particular $v\in A(v)$, whether or not $v$ is a landmark.

\begin{lemma}[Selecting landmarks]\label{lem:hitting}
Given the ordered lists $N_K(v)$, we can deterministically choose $P$ of size
$O((n/K)\log n)$ in $\Ot(nK)$ time. For every $v$ we have
$D(v)\subseteq N_K(v)$ and $|D(v)|<K$.
\end{lemma}
\begin{proof}
We repeatedly select the vertex meeting the largest number of uncovered lists.
If $s$ lists remain, their $sK$ incidences imply that some vertex covers at least
$sK/n$ of them. After $i$ selections at most $n(1-K/n)^i$ lists remain.
We store the lists, the lists containing each vertex, and a heap of the counts.
When a list is covered for the first time, we decrement the counts of its members.
Each incidence requires $O(\log n)$ time in total. Every vertex strictly closer
to $v$ than its nearest landmark occurs before the first landmark in $N_K(v)$.
\end{proof}

At each $x\in V$, we maintain the list $\mathcal A_x$ of terminals $v$ for which
$x\in A(v)$, ordered by $(d(v,x),v)$. In the \emph{list graph} $J_R$, every
consecutive pair $u,v$ in $\mathcal A_x$ gives one edge of length
\begin{equation}\label{eq:q}
                  q_x(u,v)=2\max\{d(u,x),d(v,x)\}.
\end{equation}
Different lists can give parallel edges. Since each landmark lists all terminals,
$J_R$ is connected for $R\ne\varnothing$. We write $L_t(R)=\mathcal L_t(J_R)$.
The triangle inequality gives $d(u,v)\le q_x(u,v)$. In the algorithm of
Theorem~\ref{thm:main} we use $d(u,v)$ for the same pair in $\HC$. Decreasing
these lengths can only merge components at each threshold.

\begin{lemma}[Connectivity of a list prefix]\label{lem:prefix}
For any vertex $x$ and radius $h\ge 0$, all terminals in $\mathcal A_x$ within distance $h$
of $x$ are connected in
$J_R$ at threshold $2h$. Moreover, every pair $u,v\in R$ is connected at
threshold $4d(u,v)$. Consequently, for all $z\ge 0$,
\begin{equation}\label{eq:threshold}
                     c_R(z)\le \kappa_{J_R}(z)\le c_R(z/4).
\end{equation}
\end{lemma}
\begin{proof}
The terminals within distance $h$ form a prefix of $\mathcal A_x$, and each
consecutive edge in that prefix has length at most $2h$. Let $s=d(u,v)$.
If $s<r(u)$, then $v\in A(u)$, so $\mathcal A_v$ contains both terminals within
distance $s$ of $v$. Otherwise, a nearest landmark of $u$ is within distance
$s$ of $u$ and $2s$ of $v$. Its list contains both terminals.

It follows that every edge of $\KK_R$ of length at most $z/4$ has its endpoints
connected in $J_R$ at threshold $z$. This proves the upper bound. The lower
bound follows from $q_x(u,v)\ge d(u,v)$.
\end{proof}

An insertion into a list removes at most one consecutive pair and introduces
at most two. A deletion reverses this change. By~\eqref{eq:bunch} and
Lemma~\ref{lem:hitting}, a terminal update changes $O(K+p)$ edges, and all lists
together contain at most $n(K+p)$ entries. We next improve on the direct
factor-four comparison in~\eqref{eq:threshold} by examining where the extra
components can occur.

\section{A joint bound for short and long connections}\label{sec:cutoff}

We compare the list graph below $t$ and the terminal metric above $t$ with
one optimal Steiner tree. The key observation is that for each edge of this
tree, restricting which terminals occur on a list can only delay the radii at
which the edge contributes. This is precisely the direction we need, since
we use the lists only below the cutoff.

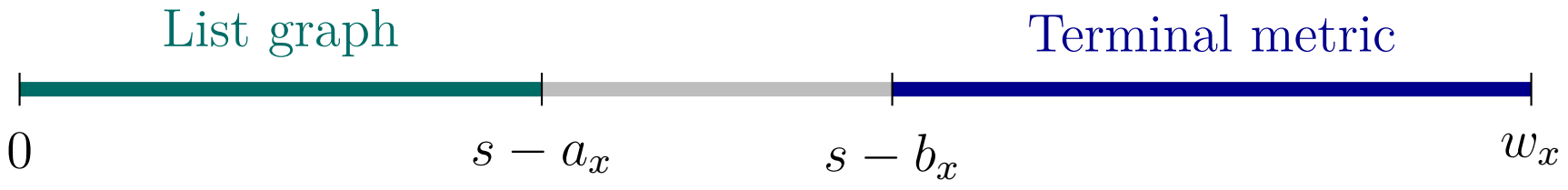
\begin{figure}[htb]
\centering
\begin{tikzpicture}[x=1cm,y=1cm,font=\normalsize]
  \draw[black!26,line width=3pt] (0,0)--(11,0);
  \draw[teal,line width=3pt] (0,0)--(3.8,0);
  \draw[blueink,line width=3pt] (6.35,0)--(11,0);
  \node[teal] at (1.9,.41) {List graph};
  \node[blueink] at (8.675,.41) {Terminal metric};
  \foreach \x/\lab in {0/0,3.8/{s-a_x},6.35/{s-b_x},11/{w_x}}{
    \draw (\x,0.12)--(\x,-0.12) node[below=2pt] {$\lab$};
  }
\end{tikzpicture}
\caption{Offsets on one edge of the optimal tree when $0<s-a_x<s-b_x<w_x$.
The list graph uses only offsets to the left of $s-a_x$, and the terminal
metric uses only offsets starting at $s-b_x$. The gap has length $a_x-b_x$.}
\label{fig:splice}
\end{figure}

\begin{lemma}[Cutoff inequality]\label{lem:cutoff}
For every nonempty terminal set $R$, every nonempty set $P$ of $p$ landmarks,
and every $t\ge 0$,
\begin{equation}\label{eq:cutoff}
      M(R)\le L_t(R)+H_t(R)\le 2\OPT(R)+(p-1)t.
\end{equation}
\end{lemma}
\begin{proof}
For the lower bound in~\eqref{eq:cutoff}, we integrate the first inequality in~\eqref{eq:threshold}
up to $t$ and add $H_t(R)$, using~\eqref{eq:low} and~\eqref{eq:tail}.

For the upper bound, let $O$ be an optimal Steiner tree for $R$ with tree
distance $d_O$. We root $O$ at a terminal $\rt$ minimizing $r(\rt)$.
For each nonroot vertex $x$ with parent edge of length $w_x$, let
\begin{equation}\label{eq:ab}
 b_x=\min_{u\in R}d_O(u,x),\qquad
 a_x=\min_{\substack{u\in R\\d_O(u,x)<r(u)}}d_O(u,x).
\end{equation}
Thus $b_x$ is the distance to the nearest terminal in $O$. For $a_x$ we
allow only terminals $u$ whose tree distance to $x$ is less than their graph
distance to $P$. Any such $u$ occurs on $\mathcal A_x$. With the convention that
an empty minimum is infinite, \eqref{eq:ab} gives $b_x\le a_x$ for every $x$.

We use $z=2h$ and $s=t/2$. At each radius $h$, we omit
the component of $\rt$ from the count. For each remaining component $U$ we define
\[
              X_U=\{x\in V(O):d_O(u,x)\le h\text{ for some }u\in U\}.
\]
The set need not be connected. We associate $U$, when possible, with the parent edge of
a vertex of $X_U$ of minimum depth, measured in number of edges from the root.
At a fixed radius, it suffices to show that the relevant sets $X_U$ are
disjoint and exclude the root.

\paragraph{Below the cutoff.}
Suppose $0\le h<s$. We consider the components of $J_R$ at threshold $2h$.
Each terminal $u$ with $r(u)\le h$ can be assigned to a nearest landmark.
By Lemma~\ref{lem:prefix}, all terminals assigned to the same landmark lie in
one component. If any terminal has this property, then so does the root.
Hence at most $p-1$ of the counted components contain such a terminal.

In every remaining component $U$, each terminal $u$ satisfies $r(u)>h$.
For $x\in X_U$, some $u\in U$ has
$d(u,x)\le d_O(u,x)\le h<r(u)$. Thus $u$ belongs to the prefix of
$\mathcal A_x$ within distance $h$. If two such sets $X_U$ intersected,
Lemma~\ref{lem:prefix} would connect the corresponding components. Also
$\rt\notin X_U$, since $\rt$ occurs on its own list at distance zero.

Let $x$ have minimum depth in $X_U$. Its parent lies outside $X_U$. We have
$a_x\le h$, and any terminal attaining $a_x$ belongs to the same prefix of
$\mathcal A_x$, hence to $U$. If $a_x+w_x\le h$, this terminal would put
the parent of $x$ in $X_U$. Therefore $a_x\le h<a_x+w_x$. Disjointness of
the sets $X_U$ gives
\begin{equation}\label{eq:smallcount}
 \kappa_{J_R}(2h)-1
 \le p-1+\sum_{x\ne\rt}\mathbf 1\{a_x\le h<a_x+w_x\}.
\end{equation}

\paragraph{Above the cutoff.}
Suppose $h\ge s$. We now use the components of $\KK_R$ at threshold $2h$.
If two sets $X_U$ intersect, a terminal from each component is within tree
distance $h$ of the same vertex. The two terminals are at graph distance at
most $2h$, so they belong to the same component. The same argument with the
root shows that $\rt\notin X_U$ for any counted component.

Again let $x$ have minimum depth in $X_U$. This time $b_x\le h$. A terminal
attaining $b_x$ lies within tree distance $2h$ of a terminal in $U$ and thus
belongs to $U$. Since the parent of $x$ lies outside $X_U$, we have
$b_x+w_x>h$. Consequently,
\begin{equation}\label{eq:largecount}
 c_R(2h)-1\le \sum_{x\ne\rt}\mathbf 1\{b_x\le h<b_x+w_x\}.
\end{equation}

\paragraph{Combining the two ranges.}
We measure both intervals for the parent edge of $x$ by the same offset
$\lambda\in[0,w_x)$. Below $s$, the edge contributes only for offsets satisfying
$a_x+\lambda<s$. Above $s$, it contributes only for offsets satisfying
$b_x+\lambda\ge s$. Since $b_x\le a_x$, these two sets of offsets are disjoint
(Figure~\ref{fig:splice}). When $a_x=\infty$, the first set is empty.
Thus each edge contributes at most $w_x$ in total in units of radius.

Integrating~\eqref{eq:smallcount} over $[0,s)$ and~\eqref{eq:largecount} over
$[s,\infty)$, and using $dz=2\,dh$, gives
\[
 L_t(R)+H_t(R)\le 2\Big((p-1)s+\sum_{x\ne\rt}w_x\Big)
                  =2\OPT(R)+(p-1)t.\qedhere
\]
\end{proof}

We next bound the contribution above $t$ using only a subset of the terminals.

\section{Replacing terminals by representatives}\label{sec:reps}

Let $S\subseteq R$, and let $\pi$ map each terminal to a representative in $S$,
with $\pi(u)=u$ for $u\in S$. Suppose that $d(u,\pi(u))\le a$ for all $u$.
Moving both endpoints of an edge to their representatives can increase its
length by $2a$. Summing this increase over all edges would give an error
proportional to $|R|$. For the part above the cutoff we can bound the error
in terms of $M(R)$ instead.

\begin{lemma}[Moving the endpoints]\label{lem:tail}
For $t>0$ and $0\le a\le t/2$,
\[
          H_t(R)\le H_t(S)\le H_t(R)+\frac{2a}{t}M(R).
\]
\end{lemma}
\begin{proof}
Under the transformed lengths $(d-t)_+$, attaching each missing terminal to
its representative adds zero weight to a tree on $S$. This proves the first
inequality.

For the other direction, we map both endpoints of every edge of a metric MST
on $R$ to their representatives. After we discard loops, the image is connected
on $S$. An edge of length $y$ maps to an edge of length at most $y+2a$, and
\[
                   (y+2a-t)_+\le (y-t)_+ + (2a/t)y .
\]
For $y\ge t$, the second term on the right is at least $2a$. For $y\le t$,
the inequality follows from $(t-y)(1-2a/t)\ge 0$. Summing over the original
tree and using the minimizing property in~\eqref{eq:tail} proves the claim.
\end{proof}

\paragraph{The graph we maintain.}
The graph $\HC$ contains every consecutive pair in $J_R$ and the clique on $S$.
For Theorem~\ref{thm:main} we give every edge its exact length in $G$.
For Theorem~\ref{thm:sparse}, we will use $q_x$ for pairs from $\mathcal A_x$
and approximate distances for the clique. The following analysis applies to
both choices. We allow each list edge to have length in $[d(u,v),q_x(u,v)]$.
For some $\delta\ge 0$, each clique edge has a fixed symmetric length satisfying
\[
                 d(u,v)\le\dd(u,v)\le(1+\delta)d(u,v).
\]
We write $\ell$ for these lengths in $\HC$, $F$ for an MST of $\HC$, and
$C=\ell(F)$ for its weight. Only a shortest copy of a parallel edge is needed
for the MST.

\begin{lemma}[Weight of the maintained tree]\label{lem:union}
If $t>0$ and $4a\le t$, then
\begin{align}
 M(R)\le d(F)\le C
 &\le L_t(R)+H_t(S)+\delta M(S) \label{eq:union}\\
 &\le 2\OPT(R)+(p-1)t+(2a/t)M(R)+\delta M(S). \label{eq:total}
\end{align}
If $t=0$ and $S=R$, then $M(R)\le d(F)\le C\le(1+\delta)M(R)$.
\end{lemma}
\begin{proof}
The lower bounds follow from $\ell\ge d$ and the fact that $F$ spans $R$.
If $|R|\le 1$, all tree weights are zero. When $S=R$, evaluating the clique
lengths on a terminal-metric MST gives $C\le(1+\delta)M(R)$.

For $t>0$ and $z<t$, each edge present in $J_R$ at threshold $z$ is
also present in $\HC$ at that threshold. Thus
$\kappa_{\HC}(z)\le\kappa_{J_R}(z)$. At $z\ge t$, Lemma~\ref{lem:prefix}
connects each terminal to its representative by threshold $4a\le t$.
Every component of $\HC$ at $z$ therefore meets $S$, so there are at most
as many components as in the clique on $S$ with lengths $\dd$ at $z$.

By~\eqref{eq:low}, the contribution below $t$ is at most $L_t(R)$. To bound
the contribution above $t$, we evaluate $(\dd-t)_+$ on an exact metric MST
of $S$. Each edge contributes at most $(d-t)_++\delta d$, giving
\eqref{eq:union} by~\eqref{eq:tail}. Lemmas~\ref{lem:cutoff}
and~\ref{lem:tail} now give~\eqref{eq:total}.
\end{proof}

The algorithm maintains only $F$. The integrals are used in the analysis.
It remains to control both $(p-1)t$ and $a/t$ without using too many
representatives.

\section{Choosing representatives under deletions}\label{sec:blocks}

We divide the sequence into blocks of $B$ updates, where $1\le B\le n$.
The last block may be incomplete. We fix the cutoff at the start of each block.

\subsection{The algorithm}

Let $R_0$ be the set of terminals at the start of a block. At any time in the
block, $U$ consists of those terminals of $R_0$ that have never been deleted
during the block, and $Y=R\setminus U$. In particular, a terminal deleted and
reinserted during the block belongs to $Y$. Every departure from $U$ requires a deletion,
and every member of $Y$ requires an insertion. Thus $|R_0\setminus U|\le B$
and $|Y|\le B$.

If $|R_0|\le B+1$, we take $t=0$ and keep $S=R$ throughout the block.
In this case there are at most $2B+1$ representatives. Otherwise, we copy
the current MST $F_0$ with its stored lengths \emph{before} removing the
previous representative clique. In the first block, $F_0$ is the MST of
the consecutive pairs alone. We remove the $B$ heaviest edges from this copy.
The remaining forest has $B+1$ trees and total length $W>0$.

For a parameter $0<\gamma\le 1$, we take
\begin{equation}\label{eq:scale}
              t=\frac{\gamma W}{16p},\qquad a=\frac{\gamma t}{8}.
\end{equation}
The first choice makes the landmark term in~\eqref{eq:total} small compared
with $W$. The second limits the error from moving terminals to representatives.

\paragraph{Forming the groups.}
We traverse each of the $B+1$ trees by a depth-first walk, using the stored
lengths and traversing every edge twice. We assign vertices to groups in order
of first visit. The first vertex starts a group. A newly visited vertex starts
another group if the walk has traveled at least $a$ since the start of the
current group. Otherwise, it joins the current group. We count the distance
traveled on the entire walk, including repeated visits. A singleton tree gives
one group.

\paragraph{Maintaining the representatives.}
From every group meeting $U$, we select its first remaining member in the
order of first visit. We also include every member of $Y$ in $S$. A deletion
from $U$ affects only its own group. If the representative is deleted, we
select the next remaining member, provided one exists. A terminal that enters
$Y$ represents itself, even if it previously belonged to a group. The partition of $R_0$ stays
fixed until the next block.

\subsection{Analysis}

The difficulty is that $W$ is computed on the initial terminal set, whereas
the error bound must hold for the current set. At each threshold, restoring
the missing terminals of $R_0$ can increase the number of components by at
most $B$. Removing the $B$ heaviest edges accounts for this difference at
every threshold simultaneously.

\begin{lemma}[Removing the heaviest edges]\label{lem:trim}
If $|R_0|>B+1$, then at every time in the block,
\begin{equation}\label{eq:trim}
                       W\le 4M(U)\le 8\OPT(R).
\end{equation}
\end{lemma}
\begin{proof}
Let $\HC_0$ be the graph whose MST was copied. It contains all consecutive
pairs with lengths at most their lengths in $J_{R_0}$. By
Lemma~\ref{lem:prefix}, at every threshold $z$,
\[
 \kappa_{\HC_0}(z)\le \kappa_{J_{R_0}}(z)
        \le c_{R_0}(z/4)\le c_U(z/4)+B .
\]
For the last inequality, we add the vertices of $R_0\setminus U$ to the
metric graph on $U$. Each addition creates at most one component.

Exactly $\kappa_{\HC_0}(z)-1$ edges of $F_0$ are heavier than $z$. Removing
the $B$ heaviest leaves exactly $(\kappa_{\HC_0}(z)-1-B)_+$ such edges,
including when some lengths coincide. Since $|U|\ge |R_0|-B\ge 2$, integration gives
\[
 W=\int_0^\infty\pos{\kappa_{\HC_0}(z)-1-B}\,dz
   \le\int_0^\infty(c_U(z/4)-1)\,dz=4M(U).
\]
Finally, $U\subseteq R$, so~\eqref{eq:metric} gives $M(U)\le 2\OPT(R)$.
\end{proof}

\paragraph{Number of representatives.}
Any two vertices in the same group are within distance $a$ in $G$. Indeed,
the portion of the walk between their first visits has length less than $a$,
and every stored length dominates the corresponding distance in $G$.
This property continues to hold after deletions, since the graph $G$ stays
fixed. It gives a map $\pi$ as in Section~\ref{sec:reps} by sending each
member of $U$ to its group representative and fixing every member of $Y$.

Each walk starts one group, and successive group starts on the same walk are
at least $a$ apart. The total length of the walks is $2W$, so the number of
groups is at most $B+1+2W/a$. Including the terminals in $Y$ and substituting
\eqref{eq:scale} gives
\begin{equation}\label{eq:size}
        |S|\le s_{\max}:=\min\{n,\,2B+1+256p/\gamma^2\}.
\end{equation}
The bound is independent of $W$ and holds also when $t=0$. Even if the
deleted terminal has high degree in $F_0$, we replace at most one representative.

\begin{proposition}[Approximation throughout a block]\label{prop:approx}
At initialization and after each update, the MST $F$ of the maintained graph
and its weight $C$ satisfy
\[
                   M(R)\le d(F)\le C\le(2+\gamma+2\delta)\OPT(R).
\]
\end{proposition}
\begin{proof}
For $t=0$, the clique on $R$ suffices by Lemma~\ref{lem:union}
and~\eqref{eq:metric}. Otherwise $4a\le t$. By Lemma~\ref{lem:trim}
and~\eqref{eq:scale},
\[
 (p-1)t\le \frac{\gamma W}{16}\le\frac{\gamma}{2}\OPT(R),\qquad
 \frac{2a}{t}M(R)=\frac{\gamma}{4}M(R)\le\frac{\gamma}{2}\OPT(R).
\]
Since $M(S)\le 2\OPT(R)$ by~\eqref{eq:metric}, substituting
in~\eqref{eq:total} yields $C\le (2+\gamma+2\delta)\OPT(R)$.
\end{proof}

In particular, we may use upper bounds on distances when forming the groups.
The stored lengths bound the group diameters and determine $W$
in~\eqref{eq:trim}.

\section{Dynamic implementation and reporting}\label{sec:implementation}

We describe the common update algorithm first. For each vertex $v$, we assume
that we have $A(v)$ and the distances from $v$ to its members. We require
constant time to obtain the length of a consecutive pair on a specified list.
Let $Q\ge 1$ be an upper bound on the time to obtain a clique edge length.
In Theorem~\ref{thm:main} both types of queries use a single distance table.
Section~\ref{sec:sparse} gives the alternative implementation for sparse graphs.

\subsection{The update algorithm}

For each pair occurring in $\HC$, we store its copies in an ordered
dictionary, indexed by length and by the list or clique supplying the copy.
We pass only the minimum length to the dynamic forest of Lemma~\ref{lem:msf}.
We insert an edge for the first copy and delete it when the last copy
disappears. A change to the minimum length requires a deletion followed
by an insertion. We maintain $\mathcal A_x$ in a balanced search tree and the
remaining members of each group in a doubly linked list. A pointer from each
member allows constant-time deletion from its group.

\paragraph{Initialization and rebuilding.}
We start with the empty forest, construct the lists for the initial terminal
set, and insert their consecutive pairs. Algorithm~\ref{alg:start} then creates
the first clique. At later block boundaries the algorithm replaces only the
clique. The previous clique is still present when we copy the tree.

\begin{algobox}{\blockstart{} (beginning a block)}
{The current terminal set $R$, its lists, and the maintained MST.}
{A new block with representatives $S$, tree $F$, and weight $C$.}
\label{alg:start}
\item Set $R_0\gets R$, $U\gets R_0$, $Y\gets\varnothing$, and the update counter to zero.
\item If $|R_0|\le B+1$, set $t\gets0$ and $S'\gets R_0$. Skip to step~5.
\item Copy $F$ with its stored lengths. Remove the $B$ heaviest edges from the copy.
      Let $W$ be the total length of the remaining edges and compute $t,a$ by~\eqref{eq:scale}.
\item Walk through each tree in depth-first order, traversing every edge twice.
      Start a group at its first vertex and at each first visit at least $a$ past the
      last group start. Let $S'$ contain the first member of every group.
\item Delete the old clique copies. Set $S\gets S'$ and insert the clique copies on $S$.
      Maintain $F$ and $C$ on every edge change.
\end{algobox}

\paragraph{Terminal updates.}
Algorithm~\ref{alg:toggle} uses the same list edits in every block.
For an insertion the old predecessor and successor, if both exist, cease to
be consecutive. For a deletion they become consecutive. We update the clique
after determining the new representatives.

\begin{algobox}{\toggle{} (updating one terminal)}
{A vertex $v$ and a valid insertion into or deletion from $R$.}
{The updated terminal set $R$, representatives $S$, tree $F$, and weight $C$.}
\label{alg:toggle}
\item If the counter equals $B$, run Algorithm~\ref{alg:start} before changing $R$.
\item Insert $v$ into $R$ or delete it from $R$. For each $x\in A(v)$, update
      $\mathcal A_x$, delete the obsolete consecutive pairs of this list, and
      insert its new consecutive pairs.
\item On insertion, add $v$ to $Y$. On deletion, remove $v$ from whichever
      of $U$ and $Y$ contains it. If it belonged to $U$ and $t>0$, remove it
      from its group as well.
\item If $t=0$, take $S'=R$. Otherwise take $S'$ to be $Y$ together with the
      heads of all nonempty groups. Update only the membership of $v$ and the
      head of its group, if affected.
\item Delete clique copies incident to $S\setminus S'$. Insert the missing clique
      copies on $S'$ incident to $S'\setminus S$. Set $S\gets S'$.
\item Increment the counter. Return the updated tree and its weight by reference.
\end{algobox}

We update the forest on every edit in both algorithms. Only the final state is
available to queries. In step~4 of Algorithm~\ref{alg:toggle}, we record the
departing and arriving representatives without copying $S$. A reinsertion
places a terminal in $Y$ even if other members of its original group remain.
Thus the group lists always contain exactly the members of $U$ when $t>0$.
The list and clique edits now give the graph of Proposition~\ref{prop:approx}
by induction on the updates.

\subsection{Analysis of the update time and space}

By Lemma~\ref{lem:hitting}, one terminal update affects fewer than $K+p$
lists. Each affected list requires a constant number of dictionary operations
and edge edits. By~\eqref{eq:size}, replacing one representative changes
$O(s_{\max})$ clique edges. Lemma~\ref{lem:msf} gives
$\Ot(K+p+s_{\max}Q)$ amortized time for these edits.

A rebuild takes $\Ot(n+s_{\max}^2Q)$ amortized time. Sorting the tree edges
and grouping the terminals take $\Ot(n)$ time, and we change at most
$O(s_{\max}^2)$ clique edges. No list $\mathcal A_x$ is rebuilt. In any prefix
of $N$ updates there are at most $\lfloor N/B\rfloor$ rebuilds after
initialization. Thus the total
time for initialization and updates, apart from constructing the static
distance structures, is
\begin{equation}\label{eq:time}
 \Ot\!\left(n(K+p)+s_{\max}^2Q+
       N\left(K+p+s_{\max}Q+\frac{n+s_{\max}^2Q}{B}\right)\right).
\end{equation}
The first two terms include all initial insertions, as required by
Lemma~\ref{lem:msf}. The lists, dictionaries, clique, and dynamic forest
together use $\Ot(n(K+p)+s_{\max}^2)$ space.

Each elementary edge update changes at most two forest edges. Consequently,
the number of changes to the selected tree during the $N$ terminal updates
is bounded by the term proportional to $N$ in~\eqref{eq:time} with $Q=1$.
This includes all exchanges made while rebuilding a clique.

\Needspace{10\baselineskip}
\subsection{Reporting a Steiner tree}

Expanding every edge of $F$ independently may traverse the same path many
times. If we process the children of a terminal only after connecting that
terminal, each expansion can stop at its first intersection with the tree.

\begin{lemma}[Reporting in time linear in the output]\label{lem:report}
Given shortest-path predecessor trees from every vertex, a list of current
terminals, and the adjacency lists of $F$, we can report a tree $T$ in $G$
spanning $R$ with $w(T)\le d(F)$ in $O(1+|E(T)|)$ time.
\end{lemma}
\begin{proof}
For $|R|\le 1$ we return the trivial tree. Otherwise, we root $F$ at the first
terminal on the list. Initially $T$ consists of this root, which we mark.
We visit parents before children. When we process a child $v$ of $u$, the
parent $u$ is already marked. If $v$ is marked, we skip the edge. Otherwise,
starting at $v$, we follow predecessors in the shortest-path tree rooted at
$u$ until we reach the first marked vertex. We add this path to $T$ and mark
its new vertices.

The path ends at or before $u$ and meets the previous tree at exactly one
vertex. Hence $T$ remains a tree containing all processed terminals. The
added weight is at most $d(u,v)$, which gives $w(T)\le d(F)$ after summation.
Each predecessor step adds one output edge. Traversal of $F$ takes $O(|R|)$
time and $|R|\le |E(T)|+1$. We allocate the mark array once and clear only
the marks made during the report.
\end{proof}

\begin{proof}[Proof of Theorem~\ref{thm:main}]
We run Dijkstra's algorithm from every vertex and store the distances and
predecessor trees indexed by vertex. We sort a copy of each distance row,
breaking ties by vertex identifier. We take
\[
        \gamma=\eps,\qquad \delta=0,\qquad
        K=B=\min\{n,\lceil\sqrt n/\eps\rceil\}.
\]
We can find $B$ by binary search on $1\le b\le n$ for the first $b$
with $\eps^2 b^2\ge n$, taking $n$ if none exists.
Lemma~\ref{lem:hitting} gives the landmarks. All edges now have exact lengths,
so $Q=1$ and $C=d(F)$. By Proposition~\ref{prop:approx},
$M(R)\le d(F)\le(2+\eps)\OPT(R)$.

When $B<n$, we have $p=\Ot(\eps\sqrt n)$ and
$s_{\max}=\Ot(\sqrt n/\eps)$ by~\eqref{eq:size}. In particular,
$s_{\max}=\Ot(B)$, and $n/B\le B$. When $B=n$, the clique contains at most
$n$ vertices and $p\le n$. Also
$n\le\lceil\sqrt n/\eps\rceil<\sqrt n/\eps+1$.
Thus in both cases~\eqref{eq:time} gives $\Ot(\sqrt n/\eps)$ amortized time
per update. The same bound holds for the amortized number of changes to $F$.

Preprocessing takes $\Ot(n(m+n))$ time, including the initial forest.
For fixed $\eps$, the dynamic structures use $\Ot_\eps(n^{3/2})$ space,
since $B<n$ for all sufficiently large $n$. The distance and predecessor
tables use $O(n^2)$ space. We keep the current terminals in a linked list with
a pointer from each terminal. We read $d(F)$ in constant time and report $T$
by Lemma~\ref{lem:report}.
\end{proof}

\section{Subquadratic space on sparse graphs}\label{sec:sparse}

The all-pairs table serves three purposes in Theorem~\ref{thm:main}. It supplies
the lengths of consecutive pairs, answers distance queries between representatives,
and gives predecessor pointers for reporting. We address these tasks separately.
For each terminal $v$, the first requires only distances from $v$ to $A(v)$. The second permits
a small multiplicative error. For the third, we can compute a Steiner tree
directly in the sparse graph when a report is requested.

\Needspace{8\baselineskip}
\subsection{Computing the lists}

We use the simultaneous Dijkstra searches of Har-Peled~\cite[Section~3.1]{hp}
with ties broken by source identifier. Initially, a common priority queue
contains $(0,v,v)$ for every vertex $v$. A record $(b,u,v)$ describes a walk
of length $b$ from source $u$ to vertex $v$. We extract the lexicographically
smallest record. We discard it if $v$ has already accepted $u$ or has accepted
$K$ sources. Otherwise, $v$ accepts $u$ at distance $b$, and for each edge
$vx$ we insert $(b+w(vx),u,x)$ into the queue.

To see why stopping at $K$ sources is valid, suppose $u\in N_K(v)$.
Then $u\in N_K(x)$ for every vertex $x$ on a shortest path from $u$ to $v$.
Indeed, any source preceding $u$ at $x$ also precedes it at $v$, by following
the same suffix and using the same tie-breaking order. Since edge weights
are positive, the predecessor of $v$ on this path is at strictly smaller
distance from $u$. Induction on distance now shows that the exact record for
$u$ reaches $v$ before any larger key can displace it. Thus the accepted
sources in order give $N_K(v)$ with exact distances.

Each vertex propagates at most $K$ labels. There are $O(n+mK)$ queue records
in total. With balanced dictionaries of accepted sources, the search takes
$\Ot(n+mK)$ time and space. We select $P$ by Lemma~\ref{lem:hitting} and run
Dijkstra's algorithm from each of its $p$ members. The vertices of $D(v)$ form the prefix of
$N_K(v)$ with distance strictly
less than $r(v)$. We store $d(v,x)$ with the entry of $v$ in $\mathcal A_x$,
which suffices to evaluate~\eqref{eq:q} in constant time.

\subsection{Distances between representatives}

A clique edge can join any two representatives. Following the landmark
approach of Agarwal and Godfrey~\cite{ag}, we search locally from one endpoint
and use a nearby landmark to complete the path. We include every vertex of
large degree among the landmarks to bound the number of choices at each step
of the search.

\begin{lemma}[Distances between representatives]\label{lem:oracle}
Let $m=\Ot(n)$, $0<\eps\le 1$, $0<\sigma\le 1/4$, and
$j=\lceil 8/\eps\rceil$. With $\Ot_\eps(n^{2-\sigma/j})$ preprocessing
time and space, we can construct
a deterministic oracle returning symmetric estimates
\[
             d(u,v)\le\dd(u,v)\le (1+2/j)d(u,v)
\]
in $O_\eps(n^{2\sigma})$ time per query.
\end{lemma}
\begin{proof}
Let $L=\lceil n^{\sigma/j}\rceil$. We compute the $L$-nearest lists by the
preceding search or take prefixes of the $K$-nearest lists when $K\ge L$.
We select a set $Z$ meeting all $L$-nearest lists by Lemma~\ref{lem:hitting}
and add every vertex of degree at least $L$. The degree sum is $2m$, so
$|Z|=\Ot(n/L)$. We store the distances from every vertex of $Z$ to every
vertex of $G$. For each $x$ we also store its nearest landmark $z_x\in Z$
and $\rho(x)=d(x,z_x)$.

\paragraph{Query algorithm.}
We order the endpoints by identifier for symmetry, and start at the first
endpoint $u$. From any $x\notin Z$, we may move to a neighbor in $G$ along
the corresponding edge, or to a vertex of $N_L(x)$ at its exact distance.
We enumerate all walks of at most $2j$ such steps by depth-first search.
We end a branch as soon as it reaches $Z$ or the target $v$.

At every visited $x$, including $u$, let $b$ be the length of the walk so far.
We consider $b+\rho(x)+d(z_x,v)$ and also $b$ itself if $x=v$. The minimum
of these candidates is our answer. Each candidate is the length of a walk
in $G$, so $\dd(u,v)\ge d(u,v)$.

\paragraph{Stretch.}
If $u=v$ the answer is zero. Otherwise, let $d_0=d(u,v)$ and fix a shortest
path from $u$ to $v$. We show that one of the enumerated walks follows a
prefix of this path far enough to obtain a good estimate. The algorithm
does not need to know the path or $d_0$.

Suppose the walk has reached $x$ along this path. If $\rho(x)\le d_0/j$,
then its candidate is at most
\[
            d(u,x)+2\rho(x)+d(x,v)\le d_0+2d_0/j.
\]
Otherwise, every vertex at distance at most $d_0/j$ from $x$ is in $N_L(x)$,
since this list contains a landmark and all those vertices are strictly
closer. We can move to the last vertex of the path within this distance,
omitting the step if that vertex is $x$. If we reach $v$ or a landmark, we
are done. Otherwise we take the next edge of the path in $G$. These at most
two steps advance by more than $d_0/j$. There cannot be $j$ such advances
on a path of length $d_0$. The search thus gives $\dd(u,v)\le(1+2/j)d(u,v)$
within $2j$ steps.

\paragraph{Time and space.}
Every vertex outside $Z$ has degree less than $L$, so there are at most
$2L$ choices per step. Evaluating a candidate takes constant time. Since
$L\le 2n^{\sigma/j}$, a query takes $O((2L)^{2j})=O_\eps(n^{2\sigma})$
time. The nearest lists and the landmark table take
$\Ot((m+n)(L+n/L))=\Ot_\eps(n^{2-\sigma/j})$ time and space to construct.
\end{proof}

\subsection{Reporting in the sparse graph}

We use Mehlhorn's algorithm~\cite{mehlhorn} to report a tree of weight at
most $M(R)$. This avoids storing the shortest paths needed to expand $F$.

For $|R|\le 1$ we return the trivial tree. Otherwise we run
multi-source Dijkstra from $R$, breaking ties by
terminal identifier. Each vertex $x$ has an owner $o(x)$, its nearest
terminal. The predecessor pointers form a forest rooted at the owners.
For every edge $xy$ with different owners we include an edge between
$o(x)$ and $o(y)$ of weight
\[
              d(x,R)+w(xy)+d(y,R),
\]
and store the original edge $xy$ with it.

Every candidate weight dominates the distance between the two owners.
Conversely, along a shortest path between two terminals, the weight of
each crossing is at most the path length. Indeed, the prefix ending at $x$
and the suffix starting at $y$ bound the two distances to $R$. The owners
along the path therefore connect the two terminals at that threshold.
At each threshold the two graphs have the same components. Both MSTs
therefore have weight $M(R)$ by~\eqref{eq:low} and~\eqref{eq:tail}.

We add the original crossing edges selected by a candidate MST to the
predecessor forest. Contracting the owner trees gives the selected MST, so
the union is a tree. We prune nonterminal leaves. Every remaining forest edge
lies on a path from an endpoint of a selected crossing to its owner. Hence
the reported tree has weight at most the sum of the selected candidate
weights, which is $M(R)\le C$. Using Fibonacci heaps in Dijkstra's and Prim's
algorithms gives $O(m+n\log n)$ time. Adding the selected edges and pruning
take $O(n)$ time, since we traverse each owner tree only once.

\Needspace{20\baselineskip}
\begin{proof}[Proof of Theorem~\ref{thm:sparse}]
We take $\gamma=\eps/2$ and $\delta=\eps/4$. For list edges we
use~\eqref{eq:q}. For the clique we use Lemma~\ref{lem:oracle}, since
$2/j\le\eps/4$. Thus $\gamma+2\delta=\eps$, and Proposition~\ref{prop:approx}
gives the claimed approximation. The forest stores $C$, so a cost query takes
constant time. The preceding construction gives the reporting bound.

We balance the time per clique query against the number of representatives
by choosing
\[
            B=\lceil n^{1/2-\sigma}\rceil,\qquad
            K=\lceil n^{1/2+\sigma}\rceil .
\]
Then $p=\Ot(n/K)=\Ot(B)$ and $s_{\max}=\Ot_\eps(B)$ by~\eqref{eq:size}.
With $Q=O_\eps(n^{2\sigma})$, the amortized update time in~\eqref{eq:time} is
\[
 \Ot_\eps\!\left(K+p+Bn^{2\sigma}
            +\frac{n+B^2n^{2\sigma}}{B}\right)
             =\Ot_\eps(n^{1/2+\sigma}).
\]
For $L=\lceil n^{\sigma/j}\rceil\le K$, the two landmark tables, the lists,
and the initial graph and forest take preprocessing time and space at most
\[
 \Ot_\eps\!\left((m+n)(K+p+n/L)+B^2n^{2\sigma}\right)
             =\Ot_\eps(n^{2-\sigma/j}).
\]
Indeed, $B^2n^{2\sigma}=O(n)$ and $3/2+\sigma\le 2-\sigma/j$ for the
stated range of parameters.

These parameter choices require only arithmetic and comparisons. For
$B,K,L$, we may replace each $\lceil n^\beta\rceil$ by
$\min\{n,2^{\lceil\beta h\rceil}\}$ for $h=\lceil\log_2 n\rceil$, obtained by doubling.
The replacement lies between $n^\beta$ and $4n^\beta$ and preserves $L\le K$.
The time, space, and stretch bounds are unchanged.
\end{proof}

\section{Scope of the approximation guarantee}\label{sec:scope}

For a unit star with $k$ terminal leaves, every tree on the terminals
in the metric closure has weight $2(k-1)$, whereas the original star
costs $k$. Thus the limiting factor of two is tight for a guarantee
on the weight of a tree in the terminal metric. The tree obtained by
expanding and merging shortest paths can be considerably cheaper.
On this example, the reporting procedure recovers the optimum.

The all-pairs distance and predecessor tables in Theorem~\ref{thm:main}
support exact distance queries and output-sensitive reporting.
Theorem~\ref{thm:sparse} shows that the same approximation ratio can
be achieved without these tables, at the expense of slower updates
and reporting. Can we obtain strongly subquadratic space together
with $\Ot_\eps(\sqrt n)$ amortized update time on sparse graphs?
Another question is whether the block construction can yield
sublinear worst-case update time while preserving the approximation
guarantee throughout a rebuild.

\section*{AI Use Statement}

This work resulted from extensive interaction between the authors and
OpenAI Astra, with the authors providing suggestions and critically
checking Astra's responses through iterative exchanges. OpenAI Astra
was also used in writing and revising the manuscript through detailed
prompts from the authors, with Gemini assisting in some parts.
The authors directed the process and evaluated the proposed ideas and
arguments. Lean files formalizing the main theorem are available
at: https://github.com/xinchen-yang/Steiner-Tree-Terminal-Update.

\clearpage
\pdfbookmark[1]{References}{references}

\end{document}